\documentclass[unnumsec,webpdf,modern,large]{mam-authoring-template}%

\makeatletter
\newif\ifhtmlbuild
\@ifundefined{ORCID}{\htmlbuildtrue}{\htmlbuildfalse} 
\ifhtmlbuild
  \usepackage{tikz}
  \usetikzlibrary{svg.path}
  \definecolor{orcidlogocol}{HTML}{A6CE39}
  \newcommand\ORCID[1]{\href{https://orcid.org/#1}{\begin{tikzpicture}[yscale=-0.035pt,xscale=0.035pt]%
    \fill[orcidlogocol] svg{M256,128c0,70.7-57.3,128-128,128C57.3,256,0,198.7,0,128C0,57.3,57.3,0,128,0C198.7,0,256,57.3,256,128z};
    \fill[white] svg{M86.3,186.2H70.9V79.1h15.4v48.4V186.2z}
                 svg{M108.9,79.1h41.6c39.6,0,57,28.3,57,53.6c0,27.5-21.5,53.6-56.8,53.6h-41.8V79.1z M124.3,172.4h24.5c34.9,0,42.9-26.5,42.9-39.7c0-21.5-13.7-39.7-43.7-39.7h-23.7V172.4z}
                 svg{M88.7,56.8c0,5.5-4.5,10.1-10.1,10.1c-5.6,0-10.1-4.6-10.1-10.1c0-5.6,4.5-10.1,10.1-10.1C84.2,46.7,88.7,51.3,88.7,56.8z};
  \end{tikzpicture}}}
  \newcommand\authormark[1]{}
  \def\received#1#2#3{}\def\revised#1#2#3{}\def\accepted#1#2#3{}
  \newenvironment{appendices}{}{}
  \@ifundefined{ltx@authors@multiline}{}{%
    \let\ltx@authors@oneline\relax
    \ltx@authors@multiline}
  
\fi
\makeatother

\theoremstyle{thmstyleone}%
\theoremstyle{thmstyletwo}%
\theoremstyle{thmstylethree}%

\begin{document}


\firstpage{1}

\title[Fast clustering 
]{Fast, CPU-based Electron Event Clustering of TPX3 files for Electron Microscopy}

\ifhtmlbuild
\author{Lucas J Martin\,\ORCID{0009-0002-8321-1630}}
\affiliation{Mechanistic Structural Biology Research Group, Max Planck Institute of Biophysics, Max-von-Laue-Stra\ss{}e 3, 60438 Frankfurt am Main, Germany}
\affiliation{Mechanistic Structural Biology Research Group, IMPRS on Cellular Biophysics, Max-von-Laue-Stra\ss{}e 3, 60438 Frankfurt am Main, Germany}

\author{Daniel Sch\"afer\,\ORCID{0009-0004-8418-4667}}
\affiliation{Mechanistic Structural Biology Research Group, Max Planck Institute of Biophysics, Max-von-Laue-Stra\ss{}e 3, 60438 Frankfurt am Main, Germany}
\affiliation{Mechanistic Structural Biology Research Group, IMPRS on Cellular Biophysics, Max-von-Laue-Stra\ss{}e 3, 60438 Frankfurt am Main, Germany}

\author{Bonnie J Murphy\,\ORCID{0000-0001-6341-9368}}
\affiliation{Mechanistic Structural Biology Research Group, Max Planck Institute of Biophysics, Max-von-Laue-Stra\ss{}e 3, 60438 Frankfurt am Main, Germany}
\affiliation{Corresponding author: \href{mailto:bonnie.murphy@biophys.mpg.de}{bonnie.murphy@biophys.mpg.de}}
\else

\author[1,2]{Lucas J Martin\ORCID{0009-0002-8321-1630}}
\author[1,2]{Daniel Schäfer\ORCID{0009-0004-8418-4667}}
\author[1$\ast$]{Bonnie J Murphy\ORCID{0000-0001-6341-9368}}

\address[1]{\orgdiv{Mechanistic Structural Biology Research Group}, \orgname{Max Planck Institute of Biophysics}, \orgaddress{\street{Max-von-Laue-Straße 3, Frankfurt am Main}, \postcode{60438}, \country{Germany}}}
\address[2]{\orgdiv{Mechanistic Structural Biology Research Group}, \orgname{IMPRS on Cellular Biophysics}, \orgaddress{\street{Max-von-Laue-Straße 3, Frankfurt am Main}, \postcode{60438}, \country{Germany}}}
\authormark{Martin et al.}
\corresp[$\ast$]{Corresponding author. \href{email:bonnie.murphy@biophys.mpg.de}{bonnie.murphy@biophys.mpg.de}}

\fi

\received{}{}{2026}
\revised{}{}{}
\accepted{}{}{}

\abstract{The availability of very fast, high-dynamic-range hybrid pixel detectors (HPD) has opened up a number of new possibilities for 4D scanning transmission electron microscopy, in particular for dose-sensitive samples including cryo-preserved biological material. The Timepix3 HPD supports an event-driven readout mode with nanosecond time resolution, removing the constraints on scanning speeds especially for low-dose imaging. Timepix3 acquisitions result in very large quantities of data that must be processed with a technique known as electron clustering to reduce file sizes and improve data quality. Here we present a lightweight, parallelized CPU-based software written in Rust for clustering event streams produced by an Amsterdam Scientific Instruments (ASI) Timepix3 CheeTah detector at speeds of more than 150~Mhit/s. This software also extracts time to digital converter (TDC) events to resolve scan position, and can be adjusted for arbitrary detector chip layouts. We conduct a search to find the optimal parameters for clustering and processing efficiency.
}

\maketitle

\section{Introduction}

Hybrid pixel detector (HPDs) are direct electron detector (DEDs) in which the semiconductor sensor and the readout chip are separate layers, allowing signals to be processed within each pixel. This design gives HPDs high dynamic range, high dose resistance, and fast readout \citep{Van_Schayck2020-xa, BALLABRIGA201810}, and their adoption in electron microscopy (EM) has opened up new possibilities in four-dimensional scanning transmission electron microscopy (4D-STEM) and STEM-electron energy loss spectroscopy (STEM-EELS). Most HPDs used for 4D-STEM read out in frames, so the time spent at each scan position (the dwell time) cannot be shorter than the frame time, which limits the speed of image acquisition. The Timepix3 HPD, developed at CERN, circumvents this limit: in event-based mode it records the coordinates and arrival time of each pixel activation with nanosecond time resolution \citep{JANNIS2022113423}. 

With event-based readout, acquisition speed is instead limited by scan coil response \cite{kumar2026scancoildelaycausesanisotropic} and detector saturation, i.e. the maximum electron flux the detector can receive due to constraints on readout speed. The relative advantage of event-driven detectors is therefore greatest in low-dose and dose-fractionated 4D-STEM where low electron fluxes are used.

In addition to probing electron-photon entanglement and ultra fast electron-electron interactions \citep{henke2025observationquantumentanglementfree, lylq-m63c} the high time resolution of the TimePix3 allows for a processing technique known as electron clustering \citep{10.1093/micmic/ozac009, KUTTRUFF2024113864, Van_Schayck2020-xa, ANNYS2025114206}. 

\begin{figure}
    \centering
    \includegraphics[width=1\linewidth]{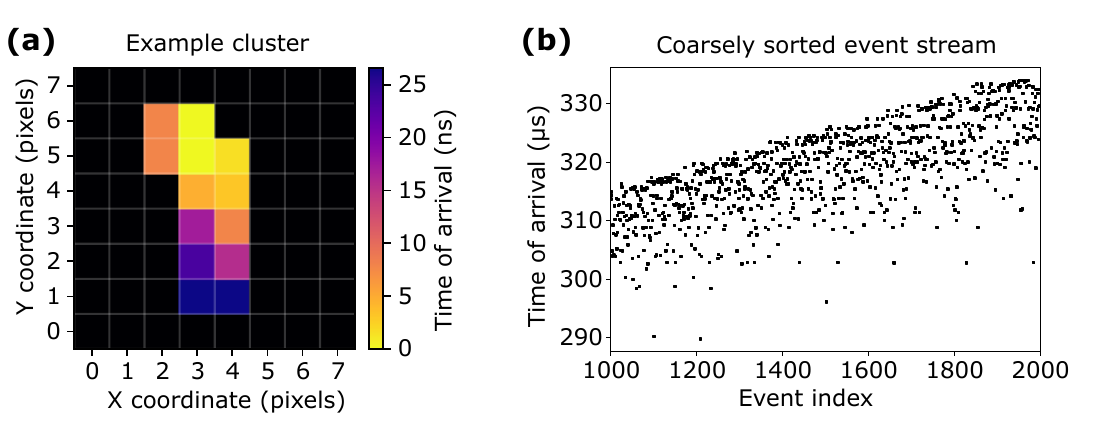}
    \caption{\textbf{(a)} A typical cluster of pixel activations caused by a 300kV incident electron on an ASI CheeTah detector. Each pixel is activated only once since pixels have a 475ns dead time after activation. \textbf{(b)} Pixel activation arrival times plotted in order of appearance in the TPX3 file. Pixel activations are coarsely sorted with respect to time and must be sorted further before clustering can be carried out. }
    \label{fig:example_cluster_and_coarse}
\end{figure}

Generally, as a charged particle scatters through the semiconductor-sensor layer in an HPD, it follows a pseudo-random path, generating many electron-hole pairs along the way. These charges are pulled towards the readout-chip layer by a bias voltage where they activate the pixel's readout electronics. Since HPDs have a thick semiconductor-sensor layer, the path of an incident electron can span multiple sensor pixels resulting in a variable number of pixel activation events \citep{MCMULLAN2007401, MCMULLAN20091126, AUAD2024113889} ($10.1 \pm 2.9$ at $300kV$ and $6.4 \pm 1.7$ $200kV$ on our detector, using Luna). An example of such a cluster is shown in figure~\ref{fig:example_cluster_and_coarse}(a). The high time resolution of the Timepix3 allows this cluster of pixel activations to be assigned to one electron, in a process known as clustering (elsewhere de-clustering) \citep{10.1093/micmic/ozac009, KUTTRUFF2024113864, Van_Schayck2020-xa, ANNYS2025114206}. 

We use an Amsterdam Scientific Instruments (ASI) CheeTah detector for recording EM data. When our detector records in event mode, pixel activations are read out asynchronously as can be seen in figure \ref{fig:example_cluster_and_coarse}(b). They must therefore be sorted by time of arrival for efficient clustering. Pixel activations within a given space and time interval of one another are grouped into clusters. Within a given cluster, the most likely position of electron incidence can be estimated and chosen as the cluster center. This localization can significantly improve the modulation transfer function (MTF) of the detector \citep{10.1093/micmic/ozac009, Van_Schayck2020-xa}. Furthermore, clustered data are more storage-efficient as fewer events need to be stored, which is an important consideration given the large quantities of data generated by event-based readout.

Software is available for clustering CheeTah detector output files, such as ASI's Luna and Tpx3HitParser \citep{vanSchayck2020tpx3EventViewer}. Currently on a standard desktop PC, Luna runs at a processing speed of under 3 million pixel events per second (Mhit/s), whereas Tpx3HitParser runs at a speed of 1 Mhit/s. A buffer-based clustering algorithm implemented in Rust is reported to reach speeds of 150Mhit/s on suitable desktop setup but does not work on the CheeTah's native TPX3 output format \citep{KUTTRUFF2024113864}. Additionally, the speed of this algorithm depends on using small buffer sizes, which is incompatible with data that are very coarsely sorted with respect to time.

For broad application of 4D-STEM and STEM-electron energy loss spectroscopy (EELS) to biological questions, which normally require large datasets \citep{Pfeil-Gardiner2024, STEMptychography} a flexible fast clustering algorithm with accurate cluster centering is required.

Here we introduce a lightweight, parallelized CPU-based software that directly works on TPX3 files, for clustering event data produced by an ASI Timepix3 CheeTah detector at high speed. This builds upon a software written and implemented in Rust by \citet{KUTTRUFF2024113864} and \citet{vanSchayck2020tpx3EventViewer} and incorporates event stream sorting and max-ToA clustering, which has been shown to estimate the coordinate of the incident electron with high accuracy \citep{Van_Schayck2020-xa}. Our software can handle very coarsely sorted event streams, like those output by the CheeTah. It also extracts time-to-digital converter (TDC) events to resolve scan position, and can be adjusted for arbitrary detector chip layouts. We conduct a search to find the optimal parameters for clustering and processing efficiency.

\begin{figure}
    \centering
    \includegraphics[width=1\linewidth]{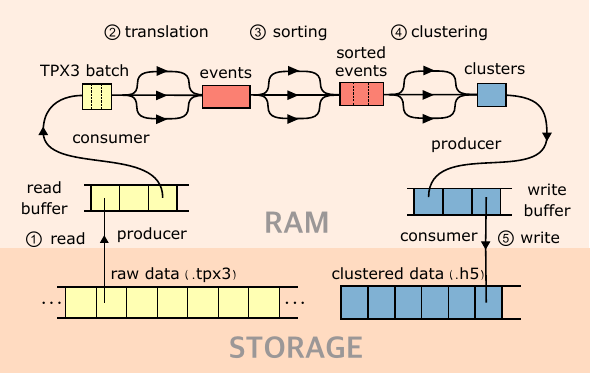}
    \caption{Flow diagram for TPX3 clustering algorithm. The 5 main data processing steps are depicted: reading, translation, sorting, clustering, and writing. Steps 2-4 are parallelized, indicated by multiple arrows. Sub-batches for simple parallelization in steps 2 and 4 are indicated with dotted lines. Data types are as follows: yellow - raw TPX3 data; orange - detector pixel activations (events); blue - Clusters. Only a fixed subset of the data being processed exist in RAM at any given time due to constrained read and write buffer sizes. TDC events are not shown in this diagram.}
    \label{algorithm}
\end{figure}

\section{Results}\label{sec2}
We developed a software that can cluster hits from the CheeTah detector's output TPX3 file at a speed of \textgreater{}150 Mhit/s on a 24-core desktop PC and a rate of \textgreater{}90 Mhit/s on an 8-core laptop. It is entirely CPU-based and parallelized for speed. The program has a small memory footprint allowing task-level parallelization. Therefore, on a high-performance computing (HPC) node with 96 CPUs it is possible to run many single-threaded instances of the program simultaneously on separate files, allowing for processing rates of \textgreater{}600 Mhit/s. Below we describe in more detail the features and performance of the software.

\subsection{Test data}
We use a Thermo Fisher Scientific (TFS) Krios G3i microscope in STEM mode, equipped with a CEFID energy filter and post-filter ASI CheeTah detector. Our detector has a 4x2 chip layout in which two of the chips are rotated to orient double columns perpendicular to the long detector axis, reducing saturation when recording EELS data. 

Test data were generated in energy filtered transmission electron microscopy (EFTEM) mode and STEM-EELS mode. In EFTEM we recorded two flatfield images with the beamstop inserted (4s acquisition, 70 Mhit/s, 2.6 GB filesize) and without the beamstop (1s, 350Mhit/s, 3.1GB). The 350 Mhit/s data are near the saturation limit of the $4\times2$ detector configuration and were used to ensure the clustering algorithm still works near maximum electron flux. We also recorded a low flux (4s, 20Mhit/s, 600MB) flatfield image without the beamstop inserted. In STEM-EELS mode we acquired a single spectrum over vacuum without scanning (50s, 70Mhit/s, 30GB), to assess the effectiveness of cluster-centering methods on spectral resolution. We have tested the robustness of clustering on other files acquired with different settings such as 4096x4096 scans with sizes up to 200GB.

\subsection{Algorithm description}
Our algorithm consists of 5 main steps depicted in figure \ref{algorithm}. Data are read from the TPX3 file in batches of fixed size into a producer-consumer buffer by a reading thread. Each batch is then translated from the TPX3 binary format into an array of pixel events and Time-to-digital converter (TDC) events. In order to process the coarsely time-sorted event stream, the batches of pixel events are sorted by time and then clustered. The batches of clustered data are moved into a producer-consumer buffer from which they are written to an output HDF5 file by a writing thread. 

We implemented this algorithm in Rust, which is a programming language known for its speed and reliability, especially for multi threading \citep{10.1145/3418295}. 

\subsubsection{File formats}
The ASI CheeTah detector outputs raw data in TPX3 format. In this format each pixel event is encoded using a 64-bit data packet, and groups of packets are separated by 64-bit headers. The packets must be decoded into coordinates, time of arrival (ToA), and time over threshold (ToT)   \citep{vanSchayck2020tpx3EventViewer}. The coordinate conversion depends on the chip layout of the detector, and can be easily adjusted by editing a layout file.

Output is written to a HDF5 file, a format with the benefits of efficient binary storage, fast input and output, possibility for compression, and wide adoption \citep{The_HDF_Group}. Each cluster is encoded using 144 bits representing the number of pixel activations, cluster coordinates, ToA, maximum pixel ToT, and the summed ToT for all pixel activations. As a result, for data with an average cluster size of 9 events per electron, the uncompressed output file is four times smaller than the input TPX3 file. For many applications further data can be discarded in post processing.

\subsubsection{Parallelization}
The translation of TPX3 data into pixel events (fig \ref{algorithm}, step 2), and the clustering of pixel events (fig \ref{algorithm}, step 4), are `embarrassingly parallel' processes. For N thread parallelization the input batches of data are split into N sub-batches and each sub-batch is processed independently in parallel. Because each sub-batch is clustered independently, pixel activations arising from the same electron but straddling the boundary between two batches or sub-batches will not be put into the same cluster, an effect that results in a slightly smaller mean cluster size. To sort pixel events in parallel we use a pattern-defeating quicksort, which is part of Rust's parallelism library \citep{pattern_defeating_quicksort}. Unlike clustering and translation, this requires communication between separate threads.

\subsubsection{Read and write}
Reading and writing are performed using producer-consumer buffers. The result is that reading and writing can run simultaneously to other processing tasks, as these do not require substantial computational resources. This helps ensure disk I/O does not become a bottleneck.

\subsubsection{Clustering}
To cluster our pixel events we use a modified version of a fast-clustering algorithm described by \citet{KUTTRUFF2024113864}. This works as follows: each new pixel event is compared to a buffer of the $B$ most recently formed clusters. If its distance from a cluster in space and time $\Delta x$ and $\Delta t$ is small enough i.e.  $\Delta x<\epsilon_{\text{space}}~\text{and}~\Delta t<\epsilon_{\text{time}}$, where $\epsilon_{space} \text{ and } \epsilon_{time}$ are selected parameters, it is added to that cluster. Otherwise, it becomes the first pixel activation in a new cluster. \citet{KUTTRUFF2024113864} found that a buffer size of $10$ was adequate for accurate clustering, which dramatically reduces the number of event-to-cluster comparisons that must be made. We note that required buffer size will depend on total flux on the detector. We have implemented 3 ways of assigning the `central' coordinate of an electron cluster, which aims to approximate the position of electron incidence: the location of the pixel event with the highest ToA, the lowest ToA, or the highest ToT.

\subsection{Additional processing}
Before clustering, corrections are applied to pixel events, as described below. These improve cluster localization accuracy and correct for uneven detector response.

\subsubsection{Removal of small ToT pixel events}
Consistent with code released by \citet{vanSchayck2020tpx3EventViewer}, we remove pixel activations with a small ToT (default threshold of 125ns). Because these events have a larger variance in their ToA \citep{AUAD2024113889}, we found that removing them marginally improves cluster centering based on ToA.

\subsubsection{Timewalk correction}
Pixel activations show a small and variable time delay, known as timewalk, which is the time for the signal to exceed the pixel activation threshold. The delay is a function of the signal's ToT because a weaker signal both takes longer to exceed the threshold and spends less time above the threshold \citep{AUAD2024113889}. The ASI software Luna carries out a measurement of this relationship, and produces a lookup table that can be used by our software to correct timewalk. Applying this correction resulted in a marginal improvement in ToA-based cluster centering.

\subsubsection{ToA readout correction}\label{Railroad time of arrival correction}	
In the CheeTah detector some double columns of pixels may have a small persistent delay in their ToA readouts, which are especially problematic for ToA-based cluster centering. These delays can be diagnosed by ASI's detector control software, SERVAL, before acquisition begins. Since the double columns affected change with each detector clock reset, we run the diagnosis after resetting the clock and deactivate the default clock reset at the beginning of each new acquisition. Our software reads a lookup table with the affected double columns as input and corrects the affected pixels prior to sorting.

\subsubsection{Correction of chip gaps}\label{Chip gap correction}	
The chips in the CheeTah are bump-bonded onto a single sensor layer with no physical gaps, but with double-wide border pixels. Therefore the incident flux in border pixels will generally be twice as high, while corner pixels receive roughly four times the flux. We replace each border pixel with two virtual pixels, and each corner pixel with four, and distribute the pixel events randomly between them. This is done before clustering.

\begin{figure}
    \centering
    \includegraphics[width=0.75\linewidth]{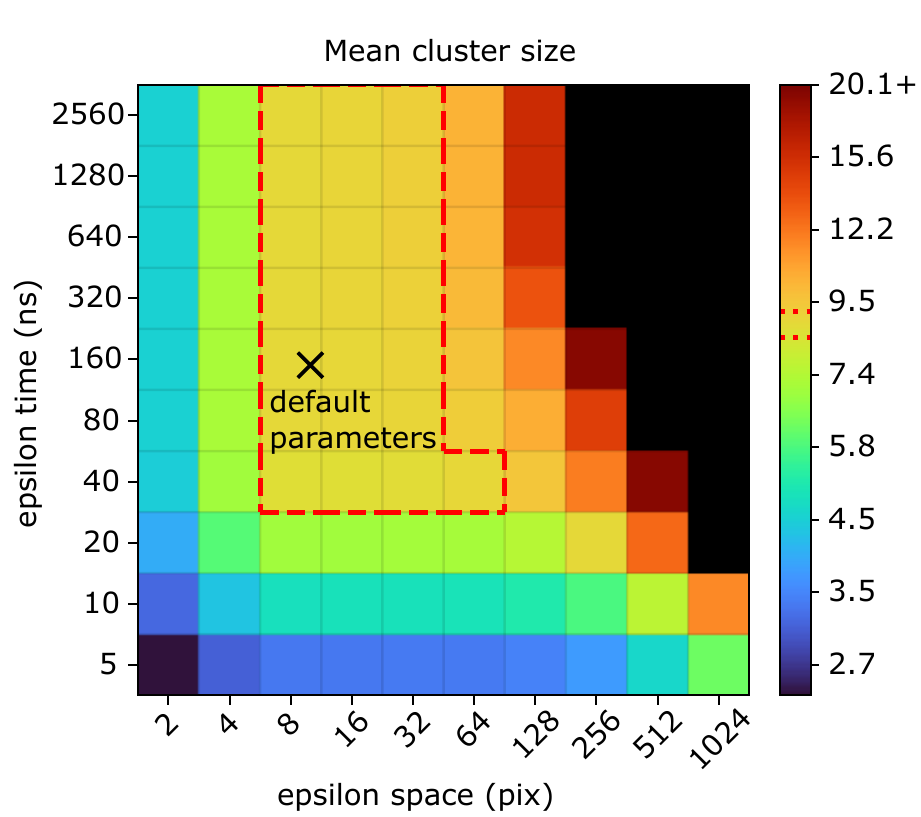}
    \caption{Dependence of mean cluster size on the maximum spatial ($\epsilon_{\text{space}}$) and temporal ($\epsilon_{\text{time}}$) separation of hits in a cluster. A dotted line delineates a region in which small changes to $\epsilon_{\text{space}}$ and $\epsilon_{\text{time}}$ hardly affect cluster size. In this region the mean cluster size is $8.4\pm0.4$ which we take as the `true' cluster size. The chosen default clustering parameters for our software ($\epsilon_{\text{space}}=10\text{pix}$ and $\epsilon_{\text{time}}=150\text{ns}$) are marked with an x. Small $\epsilon_{\text{space}}$ and $\epsilon_{\text{time}}$ values cause segmentation of clusters resulting in smaller mean cluster sizes. Large $\epsilon_{\text{space}}$ and $\epsilon_{\text{time}}$ values cause merging of clusters resulting in larger mean cluster sizes, an effect that depends on hit rate. Here the detector is operating near saturation and the flat region demonstrates that clusters are still separable using a range of suitable parameters. A similar analysis was presented by \citet{KUTTRUFF2024113864}.}
    \label{fig:cluster_parameters}
\end{figure}

\begin{figure}
    \centering
    \includegraphics[width=1\linewidth]{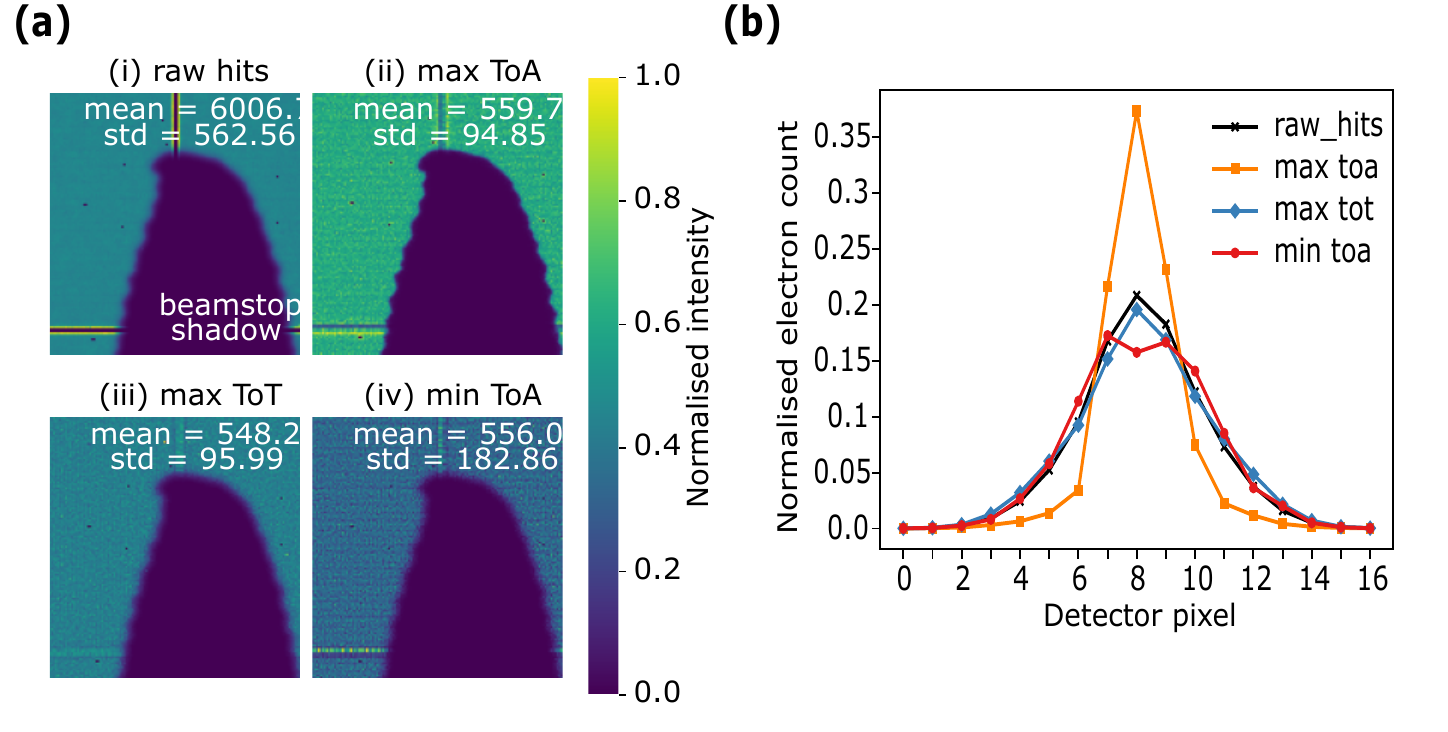}
    \caption{Comparison of three different methods of cluster centering (\textbf{a}) Images of the shadow of a beam stop with different cluster centering methods applied. The means and standard deviations of recorded counts in the illuminated region are shown. (i) In the raw data the pixels in the gap between chips were artificially added and initially register zero counts. The pixels bordering the gap register roughly twice as many hits as other pixels as they have double the collection area. (ii) Clustering using max ToA forms the sharpest image. (iii) \& (iv) Neither max-ToT nor min-ToA cluster centering methods visually improve the sharpness of the beam stop compared to summing the unclustered events. (ii) \& (iv) The gap between chips is more visible in the two time-based clustering methods, likely due to a hardware-level time delay affecting these pixels. (\textbf{b}) The zero-loss peak of an EELS spectrum at a dispersion of approximately 1eV per pixel. The zero-loss peak has the smallest FWHM when clusters are centered using max ToA.}
    \label{fig:centering_methods}
\end{figure}

\subsection{Clustering parameters}\label{clustering}
We aimed to determine which parameter values can be reliably used to cluster pixel activations and recover the position of electron incidence.
We performed a parameter search of $\epsilon_{\text{space}}$ and $\epsilon_{\text{time}}$ similar to \citet{KUTTRUFF2024113864}. For our flatfield data, $\epsilon_{\text{time}}$ was varied from 5ns to 2560ns and $\epsilon_{\text{space}}$ from 2pix to 1024pix. The resulting cluster sizes can be seen in figure~\ref{fig:cluster_parameters}. An extended flat region ($8<\epsilon_{\text{space}}<64\text{ pix}$, $40<\epsilon_{\text{time}}<2560\text{ ns}$) of stable mean cluster size ($8.4\pm0.4$) is highlighted, demonstrating that even at high flux, the spatial-temporal separation of clusters exceeds the spatial-temporal separation of events within a cluster, allowing clusters to be distinguished. Outside this region, fragmentation or merging of clusters occurs more frequently. We chose $\epsilon_{\text{space}}=10\text{pix}$ and $\epsilon_{\text{time}}=150\text{ns}$, marked in figure~\ref{fig:cluster_parameters} as our default parameters.

We tested 3 different methods of cluster centering: min-ToA, max-ToA, max-ToT. Figure \ref{fig:centering_methods}(a) shows images formed from clustered electrons of the shadow of a beamstop held above the detector. Max-ToA recreates the sharpest shadow of the beamstop consistent with results reported by \citet{Van_Schayck2020-xa}. However, this method is especially sensitive to systematic time delays between different pixels. Pixels with a time delay will appear as bright regions in max-ToA clustered images due to a bias to assign these pixels as the center of a cluster. For the same reason, pixels with a time delay will appear as dark regions in min-ToA clustered images. We have partially corrected for time delays (see section: \hyperref[Railroad time of arrival correction]{ToA readout correction}) but we note that the chip border pixels show approximately inverted contrast in the max-ToA vs min-ToA centered images, suggesting that some uncompensated time delays remain. The image formed using max-ToT cluster centering shows no such visible artifacts. Another notable difference between the methods is the standard deviation in pixel intensity within the flatfield region. This is especially high for min-ToA-based clustering but far exceeds the expected value based on Poisson counting noise ($\sigma = \sqrt{N}$ for data with a mean of $N$) for all three methods.
Applying these clustering methods to an EELS spectrum recorded over vacuum (Fig. \ref{fig:centering_methods}b) confirms that the max-ToA based centering provides the most accurate estimate of electron incidence pixel, as the zero-loss peak is sharper for this method (FWHM = 2.5pix ) compared to raw hits, max-ToT, and min-ToA  (FWHM ca. 4.5pix for all). \citet{Van_Schayck2020-xa} provided an explanation for the superior performance of max-ToA centering.  Electrons enter the semiconductor layer at relativistic speeds, much faster than the drift velocity of electron-hole pairs under the influence of the bias voltage in the semiconductor-sensor layer. As a result, electron-hole pairs generated near the point of entry, higher up in the sensor layer, will be detected at a later time than those generated as the electron moves deeper into the sensor. Therefore, the pixel activations with the highest ToA lie closest to the point of electron entry.

\begin{figure*}[!t]%
\centering
\includegraphics[width=0.75\linewidth]{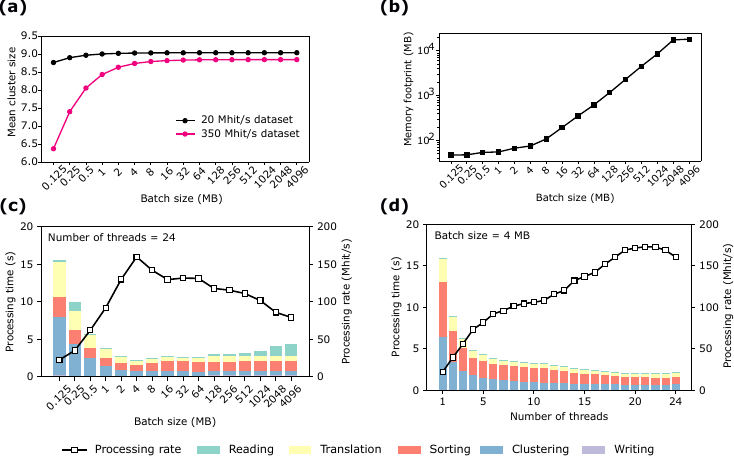}
\caption{(\textbf{a}) Effect of batch size on mean cluster size for acquisitions at two different incident hit rates (20 Mhit/s and 350 Mhit/s). Clusters may be split across the boundary between two batches or sub-batches, resulting in smaller cluster sizes as the batch size decreases. This effect is stronger for higher hit-rate data but becomes insignificant at sufficiently large batch sizes. The higher hit-rate acquisition has a smaller `true' mean cluster size, likely due to missed events as a result of detector saturation. Both datasets were processed with 24 threads. (\textbf{b}) The program's maximum memory footprint as a function of batch size when clustering a large (30GB) file. The memory requirement is much smaller than the file size and increases as batch size increases.(\textbf{c}) Dependence of processing time and rate on batch size. Each data point is the average of 10 program executions on a small 3GB file. Processing rate increases with batch size up to a batch size of 4MB, at which point it begins to decrease. Very large batches lead to lower processing speeds due to more time spent reading the TPX3 file. (\textbf{d}) Dependence of processing time and rate on thread count for a batch size of 4 MB. Processing rate peaks at 170 Mhit/s with 22 threads. For \textbf{(c)} and \textbf{(d)}, we ran the software 10 times for each set of parameters and took averages, the error bars were too small to see on this plot. Before each run we re-evicted the file from the PC's cache to ensure that the file was re-read from storage rather than served from RAM. }

\label{fig:processing_parameters}

\end{figure*}

\subsection{Processing parameters}\label{processing params}
We assessed the optimum parameters for clustering a 3GB flat-field TPX3 file on a 24-core desktop PC running Linux. 

The dependence of mean cluster size on batch size for two different hit rates can be seen in figure \ref{fig:processing_parameters}a. Due to our approach of processing all batches and threads independently, clusters of events may be split across the boundary between two batches or the boundary between two parallel segments of a batch. This results in a smaller mean cluster size. This effect is stronger for data with a higher hit rate. This effect becomes irrelevant at larger batch sizes, even when there is a high flux on the detector due to fewer boundaries between batches. We recommend a batch size of 4MB or larger which corresponds to around 500,000 pixel events (64 bits per event). The higher flux data converges to a smaller mean cluster size due to the effect of detector saturation, which has caused some pixel events to go undetected.

A cost of using a larger batch size is in increasing the memory footprint of the software which is nevertheless small (Fig~\ref{fig:processing_parameters}b). Generally, the memory requirement is independent of file size. 

Processing speed is highest for an intermediate batch size, in our case 160 Mhit/s at 4MB batch size with 24 threads (Fig~\ref{fig:processing_parameters}c). The amount of time spent on each task varies with batch size though we note this may depend on the specific hardware setup. The processing rate and amount of time spent on different tasks, are plotted as a function of thread number in figure~\ref{fig:processing_parameters}(d). The most CPU efficient way to run the software is with one thread, allowing a processing rate of 20Mhit/s per CPU. Therefore, we tried simultaneously clustering 96 TPX3 files in single-threaded mode on a 96-CPU high-performance computing (HPC) node and achieved an average processing rate of over 600Mhit/s with a total memory footprint of 5GB. Speed here is likely limited by storage bandwidth. When executing these benchmarks, we noticed that some of the TPX3 files output by the CheeTah were slower to read than identical copies, which may be related to how the data are distributed on our computer's NVMe storage. This effect was unpredictable, so our benchmarks were performed on copies rather than original files.

\section{Conclusion}\label{sec4}

Raw TPX3 files from the CheeTah detector are large and coarsely sorted in time, and current tools for clustering these files are slow. We developed a lightweight parallelized CPU-based clustering software that directly reads TPX3 files and outputs clustered HDF5 files. We reached processing rates of \textgreater{}150 Mhit/s on a 24-core desktop PC and \textgreater{}90 Mhit/s on an 8-core laptop. The software has a small memory footprint which allowed us to achieve a processing rate \textgreater{}600 Mhit/s by running many single-threaded instances of the program simultaneously on a 96-CPU HPC node. Our processing pipeline is still not real-time and our files must be written out by the detector before being processed.

As our low-dose 4D-STEM acquisitions typically average 80Mhit/s, a practical benefit of our tool is that it allows clustering of TPX3 data faster than they are produced, which is advantageous given that clustering our data resulted in a fourfold reduction of file size. To deal with the disordered event stream from the CheeTah detector, our software re-sorts events with respect to time before clustering. Even with high-electron-flux data, clusters were separable with appropriate values for $\epsilon_{\text{space}}$ and $\epsilon_{\text{time}}$. Using max-ToA centering allowed us to significantly improve the electron localization. 

Time-based cluster centering introduces artifacts in the gaps between chips which were not visible with ToT-based cluster centering. We also observed a larger than expected standard deviation in electron counts per pixel, suggesting increased sensitivity and/or intrinsic time delays in certain pixels. There is potential to correct for the time delays on a pixel-by-pixel basis and this should be explored in the future to improve the uniformity of the detector response. 

Electron clustering is the first, often unavoidable step in processing event-based electron data. Our work demonstrates accuracy and speed of a batch-based clustering algorithm, and provides a tool ready to use with the ASI CheeTah detector.

\section{Availability}

\begin{appendices}
The software developed for this work will be made publicly available upon publication of this article.
\end{appendices}

\section{Competing interests}
No competing interest is declared.

\section{Author contributions statement}
B.J.M. and L.J.M. conceived the experiments. L.J.M wrote the software. D.S. and L.J.M conducted the experiments. All authors analyzed the results. B.J.M and L.J.M wrote and reviewed the manuscript with input from all authors.

\section{Acknowledgments}
This work was supported by funding from the Max Planck Society (to B.J.M), the Deutsche Forschungsgemeinschaft (DFG, German Research Foundation) – Agreement No. 414985841, and the European Research Council (ERC-StG ‘REEL-EM’, Agreement No. 101116848, to B.J.M.). We would also like to thank Peter Baum and J. Kuttruff for sharing their clustering code; Özkan Yildiz and Juan Castillo for IT support; and Erik Maddox, Francisco Vega, and others from Amsterdam Scientific Instruments for helpful discussions.
AI tools (Claude Opus 5, ChatGPT 4 and 5, and Gemini 3) were used to assist with code translation and debugging, to draft small sections of code, and to draft scripts for benchmarking and data visualisation. Claude Opus 5.5 was used for minor edits of the manuscript text to improve clarity and readability. All AI-generated code and modifications were reviewed and validated by the authors, who take full responsibility for the accuracy of the published software and results.

\bibliographystyle{plainnat}
\bibliography{reference}
\end{document}